\documentclass[aps,prb,10pt,twocolumn,superscriptaddress,floatfix,nofootinbib]{revtex4-2}
\usepackage{amsmath,amssymb,bm,graphicx}
\usepackage{xcolor}
\usepackage[colorlinks=true,linkcolor=blue!45!black,citecolor=blue!45!black,urlcolor=blue!45!black]{hyperref}
\hypersetup{pdftitle={Predicting spatial coherence in two-dimensional Bose systems with anisotropic long-range hopping},pdfauthor={Chao Zhang}}
\newcommand{\bk}{\bm{k}}
\newcommand{\bq}{\bm{q}}
\newcommand{\br}{\bm{r}}
\newcommand{\dd}{\mathrm{d}}

\newcommand{\hc}{\mathrm{H.c.}}
\newcommand{\tx}{t_x}
\newcommand{\ty}{t_y}
\newcommand{\rt}{t_y/t_x}
\newcommand{\T}{T/t_x}
\newcommand{\D}{\mathcal D}
\newcommand{\F}{\mathcal F}
\begin{document}
\title{Predicting spatial coherence in two-dimensional Bose systems\texorpdfstring{\\}{ }with anisotropic long-range hopping}
\author{Chao Zhang}
\email{chaozhang@ahnu.edu.cn}
\affiliation{Department of Physics, Anhui Normal University, Wuhu 241002, China}
\begin{abstract}
We study the anisotropic scaling of spatial coherence in
two-dimensional Bose systems with long-range hopping along one
axis. For hard-core bosons with inverse-square hopping along the
length of the lattice and nearest-neighbor hopping across its width,
we find evidence for long-range order at finite temperature.
Equal-time one-body correlations approach a common condensate
density with distinct power laws along the two axes.
A classical theory of phase fluctuations unifies these power laws
through a universal scaling function. As the longitudinal separation
increases, the correlations spread over a transverse distance
proportional to its square root.
This scaling explains why widening the lattice can strengthen or
weaken correlations at a fixed separation, depending on how the
length changes. From correlations measured at a single lattice size,
we predict how they decrease with transverse separation on lattices
of different sizes and shapes. Quantum Monte Carlo simulations
confirm these predictions. Temperature and the long-range hopping strength
set a lower bound on the amplitude of the transverse power-law
correction.
\end{abstract}
\maketitle
\setlength{\abovedisplayskip}{6pt plus 2pt minus 2pt}
\setlength{\belowdisplayskip}{6pt plus 2pt minus 2pt}
\setlength{\abovedisplayshortskip}{3pt plus 2pt minus 1pt}
\setlength{\belowdisplayshortskip}{4pt plus 2pt minus 1pt}

\section{Introduction}

In two dimensions, thermal phase fluctuations prevent
Bose--Einstein condensation at finite temperature when hopping
is short ranged~\cite{MerminWagner1966,Hohenberg1967}. Below the
Berezinskii--Kosterlitz--Thouless transition, the system can
still sustain superflow, with one-body correlations that decay
algebraically~\cite{Berezinskii1971,KosterlitzThouless1973}.
Long-range hopping can raise the energy cost of long-wavelength
phase fluctuations enough to stabilize true long-range
order~\cite{Peter2012,Defenu2023,Yao2025LongXY,Sbierski2024Dipolar}.
If particles can make long hops along only one axis, how do
these hops affect spatial coherence along the other?

\begin{figure*}[t]
\centering
\includegraphics[width=.74\textwidth]{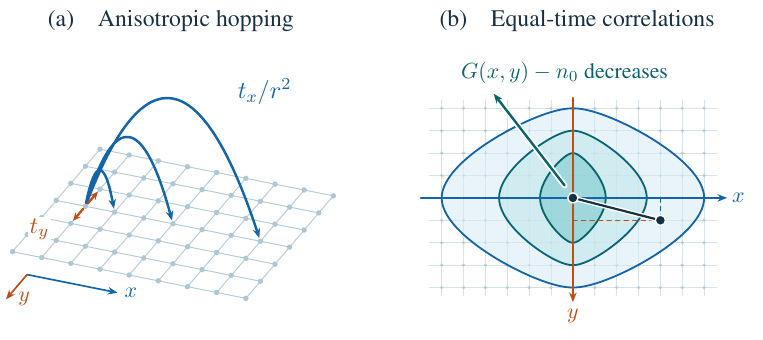}
\caption{(a) Inverse-square hopping along $x$ and nearest-neighbor hopping
along $y$. (b) On each contour, the one-body correlation $G(x,y)$
between the center and a site at $(x,y)$ is constant. The arrow
points toward smaller $G(x,y)-n_0$ [Eq.~(\ref{eq:shape})].}
\label{fig:model}
\end{figure*}

An instructive example is an array of chains with
inverse-square hopping along each chain and nearest-neighbor
hopping between chains [Fig.~\ref{fig:model}(a)]. An isolated
chain with this hopping law cannot sustain a condensate at
finite temperature~\cite{Bruno2001,Orignac2025LRH}. Any such
order must therefore emerge from the coupling between chains.
At long distances, the static phase mode governs equal-time
correlations at finite temperature. A classical $XY$ model
with the same anisotropic bond geometry describes these
fluctuations. Defenu \emph{et al.}~\cite{Defenu2016Axes}
studied how this anisotropy affects the critical behavior
of long-range spin systems.

In the ordered phase, the energy cost of a long-wavelength
phase modulation depends on its direction. Inverse-square
hopping gives a term linear in $|k_x|$ along the chains,
while nearest-neighbor hopping gives a term quadratic in
$k_y$ across them. With this momentum dependence, long-wavelength
modes make a finite contribution to the phase variance, allowing
the coupled chains to order at finite temperature.
Balancing the two terms gives a characteristic
transverse distance proportional to the square root of the
longitudinal separation $|x|$ [Fig.~\ref{fig:model}(b)].
The equal-time one-body correlation function $G(x,y)$ then
approaches a common condensate density $n_0$ with different
power laws along the two axes. The leading correction decays
as $1/\sqrt{|x|}$ along the chains and as $1/|y|$ across them.

These two power laws are limits of a single scaling
function. Kuklov \emph{et al.}~\cite{KuklovCorrelations} derived
this function for the ground-state correlations of an
incoherent transverse quantum fluid (iTQF), a one-dimensional
superfluid channel with diffusive phase
relaxation~\cite{Kuklov2024Fluids,Kuklov2025Review}.
In a quantum comb, the backbone forms the channel and the
teeth serve as reservoirs~\cite{RP2025}. In a classical $XY$
realization, the space-time correlations of the channel are
reproduced on a single plane coupled to an array of critical
planes~\cite{Hu2026Quasi,ZhangClassical}.

The same scaling function can also emerge from a different
microscopic mechanism. In the two-dimensional Bose lattice
considered here, all sites are equivalent. There is no
distinguished channel or separate reservoir. The different
hopping ranges along the two axes make the system anisotropic
even when the nearest-neighbor hopping amplitudes are equal. Inverse-square hopping along $x$ generates the $|k_x|$
term directly. Its counterpart in the iTQF phase action is
$|\omega|$, where $\omega$ is the imaginary-time frequency.
The ground-state space-time scaling of the iTQF thus appears
in equal-time spatial
correlations at finite temperature. Here $x$ corresponds
to an imaginary-time interval in the iTQF and $y$ to a
distance along the channel.

The length and width of a finite Bose lattice scale
differently, just as the separations $x$ and $y$
do~\cite{Caracciolo2003,Hucht2002}. Can the classical theory
of phase fluctuations that describes the spatial dependence
of $G(x,y)$ also predict how coherence changes with lattice
size and shape? We focus on whether widening the lattice
strengthens or weakens coherence at a fixed separation. This prediction
depends in part on the amplitude of the transverse $1/|y|$
correction. We therefore ask how strongly long-range hopping
along $x$ constrains this amplitude.

In this paper, we address these questions by combining
classical phase theory with quantum Monte Carlo (QMC)
simulations of hard-core bosons on the coupled chains.
We use correlations measured along both axes at one lattice
size to predict how coherence varies with transverse separation
on lattices of different sizes and shapes. The decay of
correlations across the chains also allows us to distinguish
the scaling function of an iTQF from that of a coherent
transverse quantum fluid (TQF)~\cite{KuklovCorrelations,Zhang2024Superclimb,KuklovDomain2024}.
We use the Bogoliubov inequality to determine how long-range
hopping along the chains constrains the transverse amplitude.

The remainder of this paper is organized as follows.
Section~\ref{sec:order} introduces the model and presents
evidence for condensation. Section~\ref{sec:spatial} develops the
finite-size predictions. Section~\ref{sec:response} examines the
amplitude bound, predictions without fitting one-body
correlations, and the density response.
Section~\ref{sec:transition} locates the thermal transition.
Section~\ref{sec:conclusions} summarizes the results.
Appendix~\ref{app:geometries} derives the scaling function and bound.
Appendix~\ref{app:profiles} examines finite-distance corrections.

\section{Model and finite-temperature condensation}
\label{sec:order}

\subsection{Model and observables}

We consider hard-core bosons at half filling ($\langle n\rangle=1/2$)
on a periodic rectangular lattice of length $L_x$ along the
long-range hopping direction and width $L_y$ transverse to it
[Fig.~\ref{fig:model}(a)]. The Hamiltonian is
\begin{align}
 H={}&-\tx\sum_i\sum_{1\le r<L_x/2}
 \frac{b_i^\dagger b_{i+r\hat{x}}+\hc}{r^2}\nonumber\\
 &-\ty\sum_i(b_i^\dagger b_{i+\hat y}+\hc).
 \label{eq:H}
\end{align}
Here $b_i$ annihilates a boson at site $i$. The amplitudes
$\tx$ and $\ty$ refer to nearest neighbors along $x$ and $y$,
respectively. Only the bonds along $x$ extend beyond nearest
neighbors. The sums run over positive displacements and omit
$r=L_x/2$ for even $L_x$. We use $\tx$ as the energy unit and
set the lattice spacing, $\hbar$, and $k_{\rm B}$ to unity.

We use continuous-time loop QMC~\cite{Evertz}
to measure the equal-time one-body correlation function and
the momentum occupation per site,
\begin{align}
 G(\br)&=\langle b^\dagger_{\br} b_{\bm 0}\rangle,\nonumber\\
 P(\bk)&=\frac{1}{V}\sum_{\br}e^{i\bk\cdot\br}G(\br),\quad V=L_xL_y .
 \label{eq:occ}
\end{align}

The zero-momentum occupation per site $P=P(\bm 0)$ is the
spatial average of $G(x,y)$. We compare it with the correlations
at half the lattice length, $G(L_x/2,0)$, and half the width,
$G(0,L_y/2)$.
For a uniform condensate, all three quantities should approach
the same nonzero condensate density $n_0$ in the thermodynamic
limit.

\begin{figure*}[t]
\centering
\includegraphics[width=\textwidth]{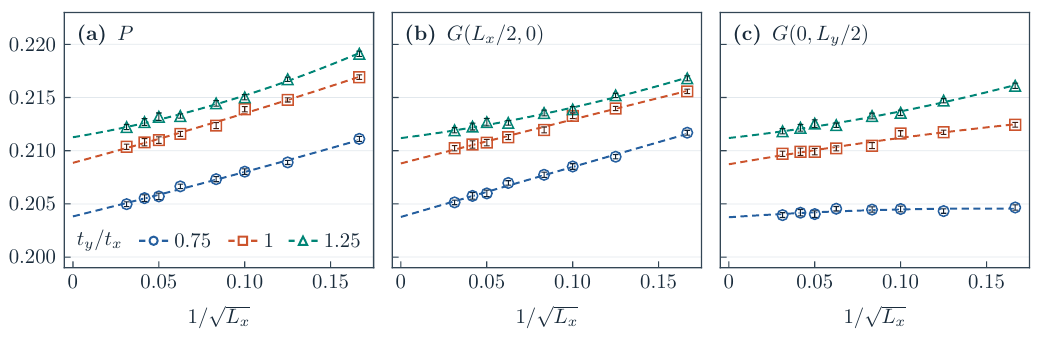}
\caption{Condensate estimates at $\T=0.8$ on $L_x=m^2$, $L_y=2m$.
In each panel, the three curves correspond to different transverse
hopping amplitudes, $\rt=0.75$ (blue circles), $1$ (orange squares),
and $1.25$ (green triangles). We measure (a) $P$, (b) $G(L_x/2,0)$,
and (c) $G(0,L_y/2)$ on the same QMC configurations at each coupling.
Each dashed curve is a separate quadratic fit in $1/m$ with its own intercept.
Error bars denote one statistical standard error and can be smaller
than the symbols.}
\label{fig:order}
\end{figure*}

\subsection{Classical phase fluctuations}

A classical $XY$ bond costs $J[1-\cos(\phi_i-\phi_j)]$ when
its endpoints differ in phase. To quadratic order, a bond of
length $r$ contributes a Fourier weight proportional to
$J[1-\cos(rq)]$, where $q$ is the momentum along the bond.
Summing over bonds gives the same two functions as in the
Bose dispersion,
$\varepsilon(\bk)-\varepsilon(\bm 0)=\tx D_x(k_x)+\ty D_y(k_y)$,
with
\begin{equation}
 D_x(q)=2\sum_{1\le r<L_x/2}\frac{1-\cos(rq)}{r^2},
 \quad D_y(q)=4\sin^2\!\tfrac{q}{2}.
 \label{eq:D}
\end{equation}
As $L_x\to\infty$, the Fourier series for $D_x'(q)$ sums to
$\pi-q$ for $0<q<2\pi$. Integrating from $0$ to $|q|$ gives
$D_x(q)=\pi|q|-q^2/2$ for $|q|\le\pi$. In the transverse direction,
$D_y(q)\simeq q^2$ at small $q$.

The inverse-square bonds thus generate the $|k_x|$ term
directly in the classical model. In a short-range $XY$ model,
coupling to critical planes can generate the same term~\cite{Hu2026Quasi,ZhangClassical}. For the ordered Bose system we
use the same long-wavelength form for the free energy of a
static phase configuration,
\begin{equation}
 F_\phi=\tfrac12\sum_{\bk}\D(\bk)|\phi_{\bk}|^2,\quad
 \D(\bk)=A|k_x|+Bk_y^2 .
 \label{eq:kernel}
\end{equation}
The coefficient $A$ sets the free-energy cost of phase variations
along the long-range bonds and $B$ is the transverse stiffness.
Inverse-square hopping along $x$ gives the $|k_x|$ term,
while nearest-neighbor hopping along $y$ gives the $k_y^2$ term.
The renormalized coefficients $A$ and $B$ depend on the
microscopic parameters and temperature.

At temperature $T$, the variance of each nonuniform mode
follows from equipartition, $\langle|\phi_{\bk}|^2\rangle=T/\D(\bk)$.
Integrating over $k_y$ leaves a term proportional to
$1/\sqrt{|k_x|}$, which is integrable at $k_x=0$. Phase differences
then have finite variance at large separations. This harmonic
argument allows a nonzero plateau in $G$ but does not establish
that the microscopic system orders at a given temperature.

\subsection{Finite-size evidence for condensation}

Shifting the phase of an entire row parallel to $x$ leaves
$G(x,0)$ unchanged. Relative phase fluctuations between
rows reduce $G(x,y)$ for $y\ne0$.

These shifts have $k_x=0$ and, apart from the overall phase,
$k_y\ne0$. With transverse kernel $B D_y(k_y)$, they
contribute a local phase variance
\begin{equation}
 \frac{T}{BV}\sum_{k_y\ne0}\frac{1}{D_y(k_y)}
 =\frac{T(L_y^2-1)}{12B V}.
 \label{eq:soft}
\end{equation}
On square lattices this approaches $T/(12B)$. Balancing
the two terms in Eq.~(\ref{eq:kernel}) at the smallest nonzero
momenta instead gives $L_y\propto\sqrt{L_x}$
\cite{Caracciolo2003,Hucht2002}. We therefore choose lattices of
length $L_x=m^2$ and width $L_y=2m$. As we increase $m$ at fixed
$\T$ and $\rt$, the contribution in Eq.~(\ref{eq:soft}) vanishes
as $1/m$.

The QMC results in Fig.~\ref{fig:order} support a uniform
condensate at $\T=0.8$. At each value of $\rt$, separate
extrapolations of $P$, $G(L_x/2,0)$, and $G(0,L_y/2)$ give
nearly identical positive intercepts. At $\ty=\tx$, a common
intercept describes the three correlated observables only
on the larger lattices, giving $n_0\simeq0.21$ per site
(a condensate fraction of about $42\%$). 

\begin{figure*}[t]
\centering
\includegraphics[width=\textwidth]{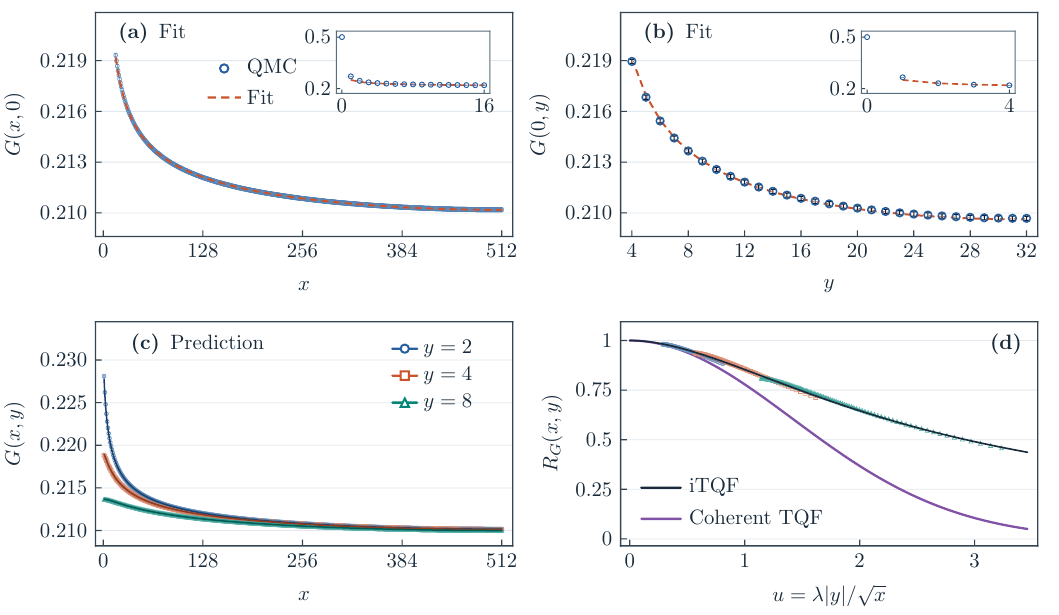}
\caption{Equal-time one-body correlations on a $1024\times64$
lattice at $\T=0.8$ and $\ty=\tx$.
(a),(b) \emph{Fit.} We fit Eq.~(\ref{eq:periodic}) once, using only
$G(x,0)$ for $16\le x\le512$ and $G(0,y)$ for $4\le y\le32$.
The dashed curves show this fit, including its extrapolation
to shorter separations in the insets.
(c) \emph{Prediction.} The solid curves show $G(x,y)$ at $y=2,4,8$
with $g_L$, $h$, and $\rho$ fixed by (a),(b).
Symbols in (a)--(c) show QMC.
(d) The ratio $R_G$ [Eq.~(\ref{eq:ratio})] uses QMC values of
$G(x,y)$, $G(x,0)$, and $G(4x,0)$ for $16\le x\le128$. Solid curves
show the iTQF (upper) and coherent TQF (lower) scaling functions,
both with $\lambda=\sqrt{\pi/\rho}$ from (a),(b).
Symbols follow (c).}
\label{fig:profiles}
\end{figure*}

\begin{figure*}[t]
\centering
\includegraphics[width=\textwidth]{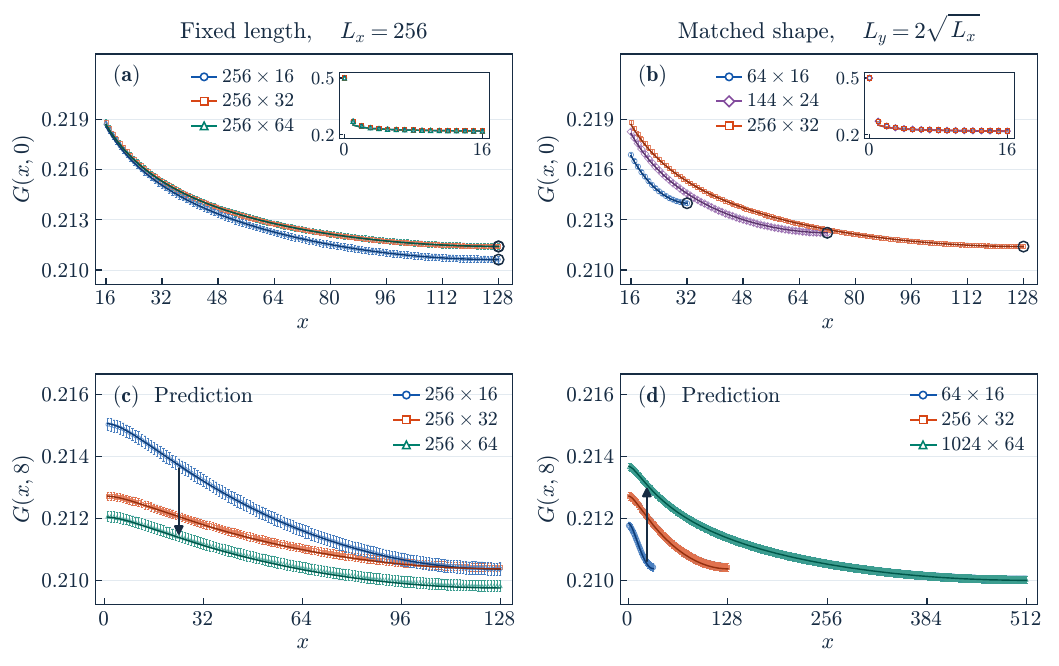}
\caption{Effect of lattice width on the one-body correlation
$G(x,8)$ at fixed $x$, $\T=0.8$, and $\ty=\tx$.
All curves use $h$ and $\rho$ from the $1024\times64$ fit
in Fig.~\ref{fig:profiles}(a),(b). Symbols show QMC.
(a),(b) On each new lattice, the circled value of $G(L_x/2,0)$
fixes the background $g_L$ in Eq.~(\ref{eq:periodic}). The solid
curves predict $G(x,0)$ at all other separations.
(c),(d) The solid curves predict $G(x,8)$ without using any data
from these panels. For the $1024\times64$ lattice in (d), we use
$g_L$ from the fit in Fig.~\ref{fig:profiles}(a),(b).
As $L_y$ increases from 16 to 64, $G(24,8)$ decreases at fixed
$L_x=256$ [downward arrow in (c)] but increases when $L_x$ grows
as $L_y^2/4$ [upward arrow in (d)].}
\label{fig:msaxes}
\end{figure*}

\section{One-body correlations and finite-size predictions}
\label{sec:spatial}

\subsection{The static mode and the scaling function}

The imaginary times of the Bose system and the iTQF play
different roles. An imaginary-time interval $\tau_{\rm i}$ in the
iTQF corresponds to a spatial separation $x$ along the long-range
hopping direction of the Bose lattice. The Bose system's own
imaginary time $\tau$ has period $\beta=1/T$. Even at equal time
($\tau=0$), all Matsubara frequencies $\nu_j=2\pi jT$ contribute
to the phase covariance $C_\phi$. For a Gaussian phase
mode with compressibility $\kappa$~\cite{Peter2012,Diessel2023},
\begin{equation}
 C_\phi(\bk,\tau=0)=T\sum_j\frac{1}{\kappa\nu_j^2+\D(\bk)}
 =\frac{T}{\D(\bk)}+O(1)
 \label{eq:reduction}
\end{equation}
as $\bk\to0$ at fixed $T>0$. The nonzero frequencies give
a finite contribution in this limit. The static term $j=0$
determines the leading long-distance tail.

Up to a rescaling of coordinates, the inverse covariance of
this static mode matches the ground-state phase kernel of
the iTQF~\cite{Kuklov2024Fluids,KuklovCorrelations,Kuklov2025Review},
\begin{equation}
 \underbrace{\frac{A}{T}|k_x|+\frac{B}{T}k_y^2}_{\text{Bose lattice}}
 \quad\longleftrightarrow\quad
 \underbrace{K_b|\omega|+n_s k^2}_{\text{iTQF channel}} .
 \label{eq:mapping}
\end{equation}
Here $n_s$ is the channel stiffness. In a quantum comb,
$K_b$ characterizes the response of the gapless reservoirs
coupled to the channel~\cite{Yan2018Baths,Yan2023Erratum,RP2025}.
Related dissipative couplings occur in superconducting
wires and boson chains~\cite{Lobos2009Wire,Ribeiro2024Dissipation,Cazalilla2026Ohmic}.
Equation~(\ref{eq:mapping}) pairs the iTQF frequency
$\omega$ with $k_x$ and the channel momentum $k$ with $k_y$.
The Bose lattice separations $x$ and $y$ thus correspond to
the imaginary-time interval $\tau_{\rm i}$ and the distance
$s$ along the channel, respectively.
The correspondence concerns static correlations alone.
It leaves the real-time dynamics of the Bose system undetermined.

For Gaussian phase fluctuations, $G(x,y)\simeq n_0\exp[C_\phi(x,y)]$
(Appendix~\ref{app:scaling}). The phase covariance $C_\phi$
vanishes at large separations, so $G(x,y)-n_0\simeq n_0 C_\phi(x,y)$.
Fourier transforming the static term of Eq.~(\ref{eq:reduction})
on the infinite plane gives the scaling form in
Fig.~\ref{fig:model}(b). For $x\ne0$,
\begin{equation}
 \boxed{G(x,y)-n_0\simeq\frac{a}{\sqrt{|x|}}\,\F(u),\quad
 u=\lambda\frac{|y|}{\sqrt{|x|}}} .
 \label{eq:shape}
\end{equation}
Here $a$ is the amplitude along $x$ and $\lambda=\sqrt{A/B}$.
At fixed $x$, the variable $u$ measures $|y|$ in units
of the transverse scale $\sqrt{|x|}/\lambda$.
The normalized iTQF scaling function~\cite{KuklovCorrelations} is
\begin{equation}
 \F(u)=\sqrt{\frac{8}{\pi}}\int_0^\infty e^{-uz}\cos(z^2)\,\dd z .
 \label{eq:profile}
\end{equation}
At fixed $u$, changing the separation from $(x,y)$ to
$(4x,2y)$ halves the leading correction to $n_0$.
Appendix~\ref{app:profiles} compares QMC and theory along three
paths of fixed $u$ [Fig.~\ref{fig:cuts}(a),(b)].

\subsection{Predicting correlations away from the two axes}
\label{sec:twoaxes}

The correlations along the two axes determine both $a$
and $\lambda$.
From $\F(0)=1$ and $\F(u)\sim\sqrt{8/\pi}/u$ at large $u$,
we obtain
\begin{align}
 G(x,0)-n_0&\simeq\frac{a}{\sqrt{|x|}},&
 a&=\frac{n_0T}{\sqrt{8\pi AB}},\nonumber\\
 G(0,y)-n_0&\simeq\frac{b}{|y|},&
 b&=\frac{n_0T}{\pi A}.
 \label{eq:axes}
\end{align}
Thus $\lambda=\sqrt{8/\pi}\,a/b$. While $a$ depends on both
$A$ and $B$, the transverse stiffness $B$ cancels from $b$.

On a periodic lattice $L=(L_x,L_y)$, we write $G_L$ to
emphasize the size dependence of $G$. The lattice dimensions
set the allowed momenta and the longest bond. Using
Eq.~(\ref{eq:D}), we obtain
\begin{align}
 G_L(\br)&\simeq g_L+h K_L(\br;\rho),\nonumber\\
 K_L(\br;\rho)&=\frac{1}{V}\sum_{\bq\ne0}
 \frac{\cos(\bq\cdot\br)}{D_x(q_x)+\rho D_y(q_y)} .
 \label{eq:periodic}
\end{align}
The background $g_L$ is uniform in space but depends on both
lattice dimensions. The nonzero momenta determine the spatial
variation. At fixed temperature and hopping ratio, we use a
common amplitude $h$ and transverse weight $\rho$ for all
geometries. Matching the singular part of the Fourier transform
of $hK_L$ to $n_0T/\D$ gives
\begin{equation}
 h=\frac{\pi n_0T}{A},\qquad \rho=\frac{\pi B}{A},
 \qquad \lambda=\sqrt{\frac{\pi}{\rho}} .
 \label{eq:matching}
\end{equation}
Using the full lattice functions at finite momenta is an
additional approximation.

All comparisons in this section are at $\T=0.8$ and $\ty=\tx$.
We fit Eq.~(\ref{eq:periodic}) once, on the $1024\times64$
reference lattice. The inputs are $G(x,0)$ for $16\le x\le512$
and $G(0,y)$ for $4\le y\le32$ [Fig.~\ref{fig:profiles}(a),(b)].
The equal-weight fit gives $g_L=0.21029(12)$ for this lattice,
$h=0.39898(28)$, and $\rho=1.20074(60)$. Only $h$ and $\rho$
are transferred to other lattice sizes. We estimate statistical
uncertainties by block bootstrap resampling at fixed fit ranges,
accounting for correlations between observables and uncertainty
in the common reference fit.

On the reference lattice all three parameters are now fixed.
The off-axis correlations in Fig.~\ref{fig:profiles}(c) decrease
with $x$, and the decrease becomes weaker as the transverse
separation grows from $y=2$ to 8. For $16\le x\le512$ the
absolute root-mean-square (rms) deviation of the prediction
from QMC is $9.71\times10^{-6}$.

\subsection{Algebraic and Gaussian tails}
\label{sec:profiles}

The iTQF and coherent TQF scaling functions both give a
transverse scale proportional to $\sqrt{|x|}$. They differ
in how fast $G(x,y)-n_0$ decays beyond this scale.
A superclimbing dislocation in solid helium is an
example of a coherent TQF~\cite{Soyler2009Superclimb,Kuklov2022Supertransport,Radzihovsky2023Edge}.
For a coherent TQF with dispersion
$D_{\rm c}k^2$, the phase propagator is
proportional to
$k^2/(\omega^2+D_{\rm c}^2 k^4)$~\cite{Kuklov2024Fluids,KuklovCorrelations}.
Integrating over frequency gives $e^{-D_{\rm c}k^2|\tau_{\rm i}|}$
up to a constant. The spatial Fourier transform gives the
Gaussian scaling function $\F_{\rm c}(u)=e^{-u^2/4}$. Both
functions start as $1-u^2/4$, but only $\F(u)$ has a $1/u$ tail.

To compare the two scaling functions, we use correlations
along $x$ to eliminate the background and amplitude.
According to Eq.~(\ref{eq:shape}), increasing $x$ to $4x$
halves the leading correction $G(x,0)-n_0$. Thus
$2[G(x,0)-G(4x,0)]\simeq a/\sqrt{x}$, and
\begin{equation}
 R_G(x,y)=1+\frac{G(x,y)-G(x,0)}
 {2[G(x,0)-G(4x,0)]}\simeq\F(u).
 \label{eq:ratio}
\end{equation}
We compute $R_G$ directly from QMC without a fit.
For the horizontal axis of Fig.~\ref{fig:profiles}(d) we use
$\lambda=1.61752(40)$ from Eq.~(\ref{eq:matching}).

The distinction is clearest at large transverse separations.
At $(x,y)=(16,8)$ we measure $R_G=0.45931(14)$, close to
the iTQF prediction of $0.462$. The Gaussian gives $0.073$.
This discrepancy persists for any choice of the Gaussian
scale, since $\F_{\rm c}(2u)=\F_{\rm c}(u)^4$.
The measured $R_G(16,4)=0.71280(10)$ would therefore imply
$R_G(16,8)\simeq0.258$ for a Gaussian.
The iTQF scaling function captures the slower decay of
$G(x,y)-n_0$ with $|y|$.

At $y=8$, the two theories predict opposite trends from
$x=16$ to 64. As Appendix~\ref{app:scaling} shows, the leading
iTQF correction on the infinite plane decreases monotonically
with $|x|$ at any fixed $y$ [Eq.~(\ref{eq:positive})].
QMC confirms this decrease [Fig.~\ref{fig:profiles}(c)].
The finite-lattice iTQF prediction [Eq.~(\ref{eq:periodic})]
agrees with the measured change in $G(x,8)$ to within
$0.6\%$. With $\lambda$ from the axial fit, the coherent TQF
predicts an increase because its Gaussian correction
$x^{-1/2}\exp[-\lambda^2 y^2/(4x)]$ peaks only at
$x=\lambda^2y^2/2\simeq84$.

\subsection{Varying the lattice width at fixed separation}
\label{sec:geometry}

How does widening the lattice affect $G_L(x,8)$ at fixed $x$?
The reference fit predicts the contribution from nonzero
momenta. To fix $g_L$ we measure one correlation along the
long-range direction at $\br_*=(L_x/2,0)$ on each new lattice.
Subtracting Eq.~(\ref{eq:periodic}) at $\br_*$ gives
\begin{equation}
 G_L(\br)\simeq G_L(\br_*)+
 h\big[K_L(\br;\rho)-K_L(\br_*;\rho)\big].
 \label{eq:reference}
\end{equation}
\begin{figure}[!t]
\centering
\includegraphics[width=\columnwidth]{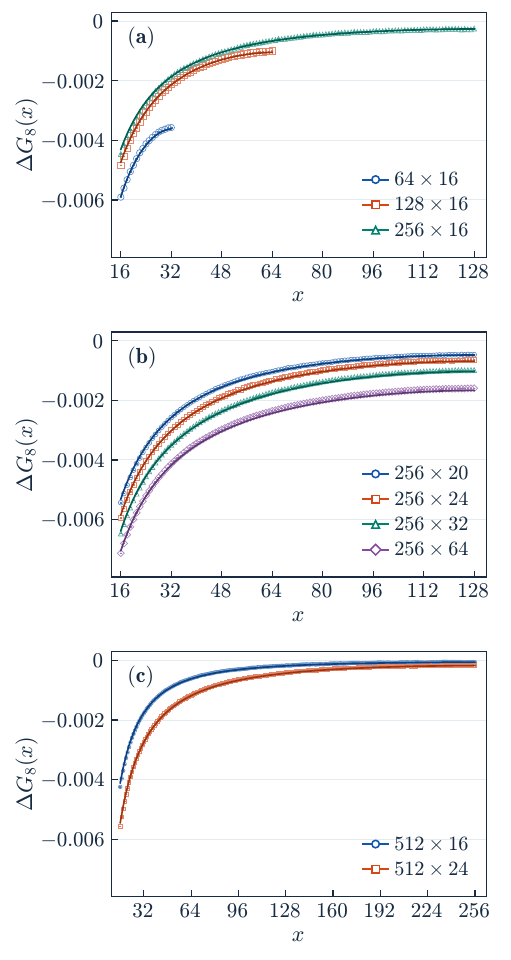}
\caption{Correlation difference $\Delta G_8(x)=G_L(x,8)-G_L(x,0)$
at $\T=0.8$ and $\ty=\tx$. At each $x$, we compare two transverse
separations on the same lattice.
(a) $L_y=16$. (b) $L_x=256$. (c) $L_x=512$.
The solid curves use only $h$ and $\rho$ from the $1024\times64$ fit
[Fig.~\ref{fig:profiles}(a),(b)] and the lattice dimensions.
The background $g_L$ cancels, so no data from the lattices
shown here enter the predictions. Symbols show QMC for $16\le x\le L_x/2$.}
\label{fig:excluded}
\end{figure}

\begin{figure*}[tp]
\centering
\includegraphics[width=\textwidth]{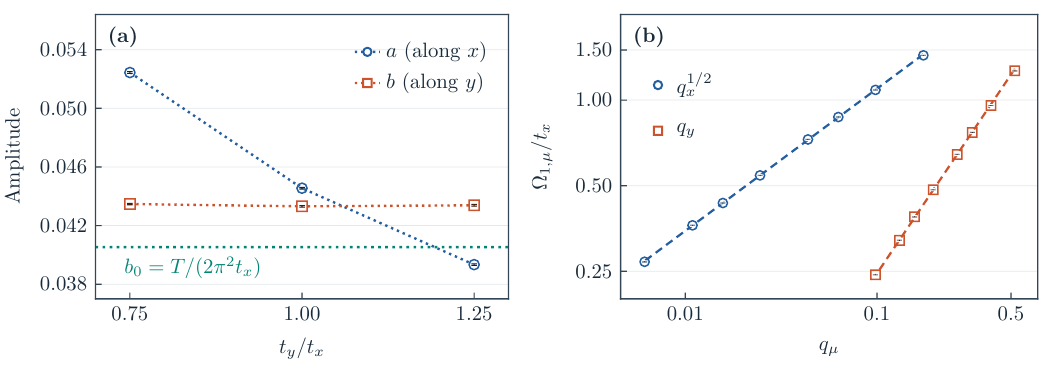}
\caption{Amplitudes of the two power-law corrections and the
density response at $\T=0.8$.
(a) At each coupling on $1024\times64$, fits to $G(x,0)$ for
$16\le x\le128$ and $G(0,y)$ for $4\le y\le8$ give $a$ and $b$
[Eq.~(\ref{eq:axes})]. These fits do not enter the predictions for $G(x,y)$.
Dotted lines connect the estimates of $a$ and $b$ and mark the
lower bound $b_0$ (green).
(b) At $\ty=\tx$ the dashed lines show $q_x^{1/2}$ and $q_y$
with prefactors fitted for $m\ge8$.}
\label{fig:response}
\par\vspace{9pt}
\includegraphics[width=\textwidth]{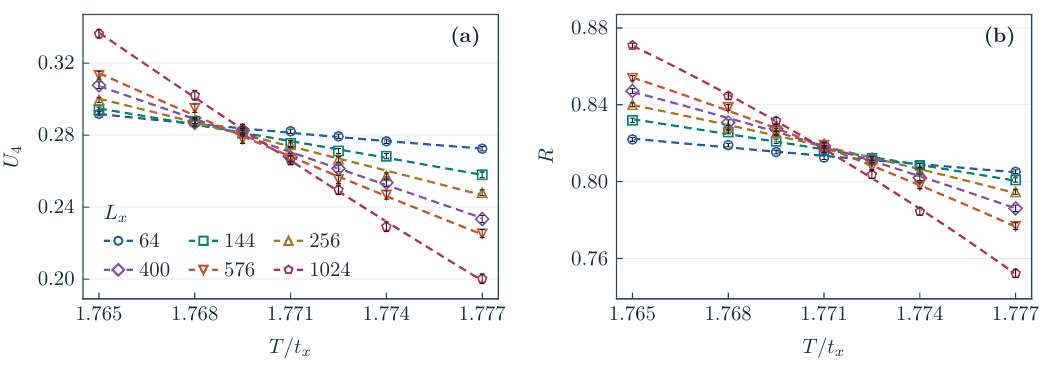}
\caption{Thermal transition at $\ty=\tx$ for the Hamiltonian in Eq.~(\ref{eq:H}).
Dashed curves show separate quadratic fits in temperature to the QMC data
for (a) the Binder cumulant and (b) the momentum ratio at each size.
The legend in (a) gives $L_x$ for both panels, with $L_y=7\sqrt{L_x}/4$.}
\label{fig:thermal}

\end{figure*}

On each new lattice, $G_L(x,0)$ and $G_L(x,8)$ share
the same background $g_L$. A single measurement along a chain,
circled in Fig.~\ref{fig:msaxes}(a),(b), therefore fixes the
background even for sites eight chains apart. With $h$ and $\rho$
from the reference fit, we predict the entire $G_L(x,8)$ curve
without using any of the QMC data in Fig.~\ref{fig:msaxes}(c),(d).

At fixed $L_x=256$, widening the lattice from $L_y=32$ to 64
leaves $G_L(x,0)$ nearly unchanged [Fig.~\ref{fig:msaxes}(a)]
but reduces $G_L(x,8)$ [Fig.~\ref{fig:msaxes}(c)].
As discussed in Sec.~\ref{sec:order}, the $k_x=0$ modes
preserve phase differences within each row but allow the
relative phases of different rows to fluctuate.

The trend reverses when the length grows with the width.
Increasing $L_y$ from 16 to 64 reduces $G_L(x,8)$ at fixed
$L_x=256$ but increases it along $L_x=L_y^2/4$ for
$16\le x\le32$ [Fig.~\ref{fig:msaxes}(c),(d)].
At $x=24$ (arrows), the background $g_L$ decreases in both
sequences while the contribution $hK_L$ from nonzero momenta
increases. At fixed length the decrease in $g_L$ dominates.
When the length grows with the width, the increase in $hK_L$
dominates. QMC confirms the predicted sign and magnitude of
both changes at $x=24$.
With the same reference values, we also predict $G(0,y)$
(Appendix~\ref{app:profiles}).

\subsection{Varying the separation on a fixed lattice}

On a given lattice we now hold $x$ fixed and increase
$y$ from 0 to 8. No reference measurement is needed because
the background $g_L$ cancels in the correlation difference
\begingroup
\begin{align}
 \Delta G_8(x)&=G_L(x,8)-G_L(x,0)\nonumber\\
 &\simeq h\big[K_L(x,8;\rho)-K_L(x,0;\rho)\big].
 \label{eq:transloss}
\end{align}
\endgroup
Every curve in Fig.~\ref{fig:excluded} uses only the lattice
dimensions and $h$ and $\rho$ from the reference fit. No
measurements on the lattices shown enter these predictions.
For $16\le x\le L_x/2$, the rms deviation from QMC pooled
over these lattices is $(1.95\pm0.05)\%$ of the rms of the
measured $\Delta G_8$. At some separations the deviations
exceed the statistical errors.

\section{Microscopic constraints on the correlation amplitudes}
\label{sec:response}

\subsection{A lower bound on the transverse amplitude}
\label{sec:amplitude}

Why should hopping along $x$ constrain correlations along $y$?
The transverse stiffness $B$ enters the scale $\sqrt{|x|}/\lambda$
but cancels from the amplitude $b=n_0T/(\pi A)$ of the
$1/|y|$ correction [Eq.~(\ref{eq:axes})].
The remaining dependence on $\ty$ enters through $n_0/A$.
At $\T=0.8$, raising $\rt$ from $0.75$ to $1.25$ reduces the
fitted $a$ by $25\%$, while the three estimates of $b$ span
less than $0.4\%$ of their mean [Fig.~\ref{fig:response}(a)].
These finite-distance fits are separate from the predictions
in Sec.~\ref{sec:spatial}.

The ratio $n_0/A$ also sets the strength of the $1/|q|$
divergence in the occupation along $x$. The Bogoliubov
inequality~\cite{Hohenberg1967} bounds this occupation from
below. In the ordered phase the leading term in the double
commutator comes from long bonds, where $G(r,0)$ approaches
$n_0$. Combining the inequality with the phase theory gives
(Appendix~\ref{app:bound})
\begin{equation}
 A\le2\pi\tx n_0,\qquad b\ge b_0=\frac{T}{2\pi^2\tx}.
 \label{eq:bmin}
\end{equation}
The bound on $b$ applies as $|y|\to\infty$ and is
independent of $\ty$. At $\T=0.8$ and $\ty=\tx$, the fit to
$G(0,y)$ gives $b\simeq0.0433$ [Fig.~\ref{fig:response}(a)].
The fit to both axes in Fig.~\ref{fig:profiles} gives
$h/\pi^2=0.040425(28)$, slightly below $b_0=0.04053$.
At finite separations, corrections to the $1/|y|$ law can
bias the estimate downward. Changing the fit affects the estimate
more than varying $\ty$. The data suggest $b\simeq b_0$ but
cannot establish $b=b_0$.

\subsection{Prediction from occupation and winding}

If $b\simeq b_0$, then $A\simeq2\pi\tx n_0$ and the parameters in
Eq.~(\ref{eq:matching}) reduce to $h\simeq T/(2\tx)$ and
$\rho\simeq B/(2\tx n_0)$. This leaves the condensate density
and the transverse stiffness to be measured.

At $\T=0.8$ and $\ty=\tx$, a separate $576\times48$ simulation
gives $P=0.21079(34)$ and a transverse winding variance
$\langle W_y^2\rangle=7.874(79)$, hence
$B=T L_y^2\langle W_y^2\rangle/V=0.5249(53)\tx$.
Taking $n_0\simeq P$ gives $h\simeq0.4$ and $\rho\simeq1.245(12)$.
The latter exceeds the value $1.20074(60)$ from the fit along both axes.
With these independent inputs, Eq.~(\ref{eq:transloss}) predicts
$\Delta G_8$ on the lattices in Fig.~\ref{fig:excluded} and on
$1024\times64$ with a relative rms deviation of $(4.1\pm1.0)\%$.
This prediction requires no fit to one-body correlations.

\subsection{Bose density response}

The static correspondence leaves open how the bosons respond
in their own imaginary time $\tau$. For the Gaussian Bose mode
of Eq.~(\ref{eq:reduction}), $E_{\bk}^2=\D(\bk)/\kappa$.
We estimate an energy scale $\Omega_1$ from the density response
at $\nu_0=0$ and $\nu_1=2\pi T$. The Fourier component of the
density fluctuation is
\[
 n_{\bq}=V^{-1/2}\sum_i e^{-i\bq\cdot\br_i}(b_i^\dagger b_i-1/2).
\]
We define the response and energy estimator by
\begin{align}
 \chi_j(\bq)&=\int_0^\beta\dd\tau\, e^{i\nu_j\tau}
 \langle n_{\bq}(\tau)n_{-\bq}(0)\rangle,\nonumber\\
 \Omega_1&=\nu_1\sqrt{\chi_1/(\chi_0-\chi_1)} .
\end{align}
For a single mode, $\chi_1/\chi_0=E_{\bq}^2/(E_{\bq}^2+\nu_1^2)$,
so $\Omega_1=E_{\bq}$.
At the smallest momenta $q_\mu=2\pi/L_\mu$ along $\mu=x,y$, write
$P_\mu=P(q_\mu\hat\mu)$ and $\Omega_{1,\mu}=\Omega_1(q_\mu\hat\mu)$.
At $\ty=\tx$, $\T=0.8$, and $m\ge8$, the log-log slopes of
$\Omega_{1,\mu}$ against $q_\mu$ are $0.502(1)$ along $x$ and
$0.990(2)$ along $y$
[Fig.~\ref{fig:response}(b)]. These slopes are consistent with
the square-root and linear energy scales implied by the Bose
phase action. A single mode gives
$VP_\mu\Omega_{1,\mu}^2\to n_0T/\kappa$ on either axis.
The ratio of these products is close to unity on the largest
lattices. The two frequencies alone cannot determine a
real-frequency linewidth.

\section{Thermal transition}
\label{sec:transition}

To locate the transition out of the ordered phase at $\ty=\tx$,
we track the Binder cumulant $U_4$ of one order parameter
component $M=\sum_i(b_i+b_i^\dagger)/(2V)$ and the ratio $R$
comparing $P_x$ and $P_y$ with $P$,
\begin{equation}
 U_4=1-\frac{\langle M^4\rangle}{3\langle M^2\rangle^2},
 \qquad R=1-\frac{\sqrt{P_xP_y}}{P}.
\end{equation}
For $L_x=m^2$, $L_y=7m/4$ and $m=8,12,16,20,24,32$,
the crossings give $T_c/\tx\simeq1.77$ [Fig.~\ref{fig:thermal}].
The estimates of $T_c$ from $U_4$ and $R$ agree more
closely when we exclude the two smallest lattices. Summing
the hopping amplitudes over all periodic images gives a
value of $T_c$ consistent with that for truncated hopping.

To examine the lattice shape near criticality independently
of the ordered-phase argument, we tune $L_y^*$ to match
$P_x=P_y$ at $\T=1.771$~\cite{Yasuda2013}. Both treatments
of the long-range hopping give an effective scaling
$L_y^*\sim L_x^{0.516}$, consistent with a square-root law
with slowly varying corrections.

\section{Conclusions}
\label{sec:conclusions}

Our QMC simulations support finite-temperature condensation
in a two-dimensional Bose lattice with inverse-square hopping
along $x$ and nearest-neighbor hopping along $y$. Equal-time
one-body correlations approach a common condensate density
$n_0$, with a $1/\sqrt{|x|}$ correction along the chains and
a $1/|y|$ correction across them. The density response is
consistent with energy scales proportional to $\sqrt{|k_x|}$
along $x$ and $|k_y|$ along $y$.

Classical phase theory unifies the two power laws through
a single scaling function of $\lambda |y|/\sqrt{|x|}$. Long hops
generate a $|k_x|$ term that plays the role of $|\omega|$ in the
iTQF phase action. Equal-time correlations on a uniform lattice
without a distinguished channel or separate reservoirs thus
reproduce the ground-state space-time scaling of an iTQF.
This correspondence is limited to static correlations.
The algebraic tail seen in QMC distinguishes the iTQF scaling
function from the Gaussian form of a coherent TQF.

Anisotropic scaling also explains how lattice shape affects
coherence. At the separations studied, QMC
confirms that widening the lattice weakens coherence at fixed
length but strengthens it when the length grows as the square
of the width. At fixed temperature and hopping amplitudes, a fit
along both axes at one lattice size predicts
$G_L(x,y)-G_L(x,0)$ on other lattices. Predicting $G_L(x,y)$
itself requires one additional longitudinal measurement per
lattice.

Long hops along $x$ constrain the amplitude $b$ of the
transverse $1/|y|$ correction. The transverse stiffness cancels
from $b$. Combining phase theory with the Bogoliubov inequality
gives $b\ge b_0=T/(2\pi^2\tx)$. The fitted amplitude varies little
with $\ty$ and lies close to the bound. Exact saturation remains
an open question. Assuming $b\simeq b_0$, we can predict
$G_L(x,y)-G_L(x,0)$ from the zero-momentum
occupation and transverse winding fluctuations on one lattice
without fitting one-body correlations.

\begin{acknowledgments}
This work was supported by the National Natural Science
Foundation of China (NSFC) under Grant No.~12674284.
The author used OpenAI Codex to assist with checking the theoretical
derivations, data analysis, figure preparation, and
manuscript revision.
\end{acknowledgments}

\begin{figure*}[t]
\centering
\includegraphics[width=0.94\textwidth]{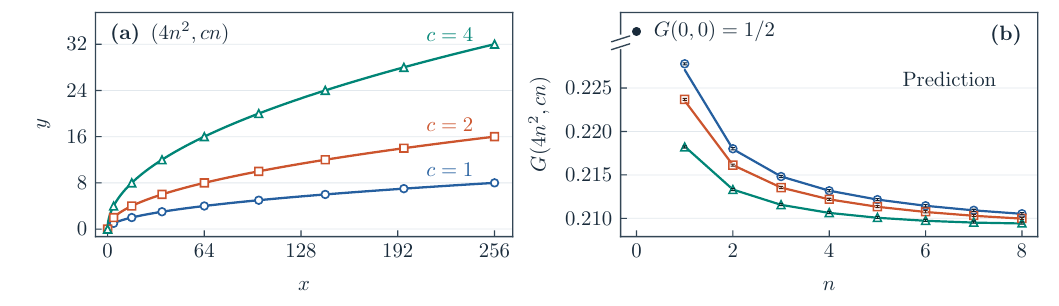}\par
\vspace{-3pt}
\includegraphics[width=0.94\textwidth]{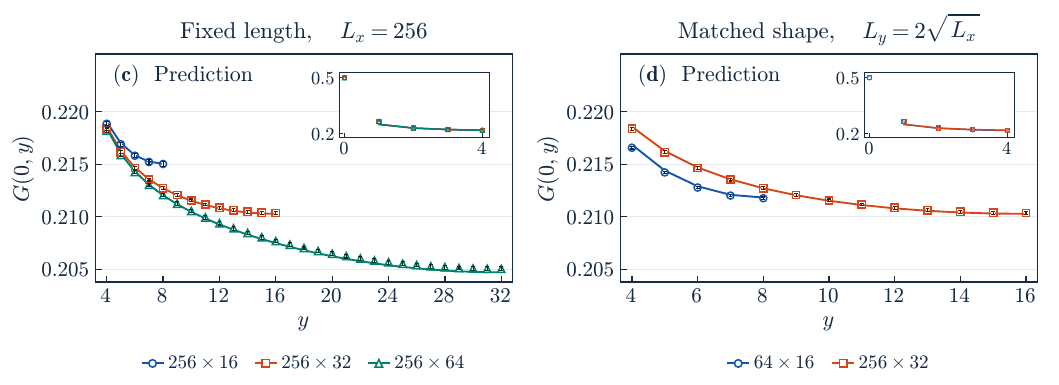}
\caption{One-body correlations at $\T=0.8$ and $\ty=\tx$.
(a) Paths $(x,y)=(4n^2,cn)$ of fixed $u$ for $c=1,2,4$.
(b) Predictions along these paths from the axial fit in
Fig.~\ref{fig:profiles}(a),(b). (c),(d) Predictions for $G(0,y)$
using the same $G(L_x/2,0)$ reference values as in Fig.~\ref{fig:msaxes}.
In (b)--(d), symbols show QMC and solid curves show the predictions.}
\label{fig:cuts}
\end{figure*}

\appendix
\section{Analysis of one-body correlations}
\label{app:geometries}
\subsection{Scaling function and monotonicity}
\label{app:scaling}

Let $\Delta\phi$ be the phase difference between two sites
separated by $\br=(x,y)$. For Gaussian fluctuations,
$\langle e^{i\Delta\phi}\rangle=\exp[-\langle(\Delta\phi)^2\rangle/2]$.
Half the variance is $C_\phi(0,0)-C_\phi(x,y)$. Absorbing the
constant factor into the long-distance limit of $G$ gives
$G(x,y)\simeq n_0\exp[C_\phi(x,y)]$.

The leading contribution to $C_\phi$ is the Fourier transform
of $T/\D(\bk)$. Integrating over $k_y$ first gives
\begin{equation}
 C_\phi(x,y)\simeq\frac{T}{2\pi\sqrt{AB}}\int_0^\infty
 \frac{\cos(k_x x)e^{-\lambda|y|\sqrt{k_x}}}{\sqrt{k_x}}\,\dd k_x .
 \label{eq:integral}
\end{equation}
For $x\ne0$, setting $z=\sqrt{k_x|x|}$ gives
Eqs.~(\ref{eq:shape}) and (\ref{eq:profile}). At $x=0$
the integral gives $T/(\pi A|y|)$ for $y\ne0$.

To determine the sign of the change with $|x|$ at fixed $y$,
write $1/\D=\int_0^\infty e^{-v\D}\,\dd v$ before transforming
both momenta. The same leading term becomes
\begin{equation}
 C_\phi(x,y)\simeq T\!\int_0^\infty\!\!\dd v\,
 \frac{Av}{\pi[(Av)^2+x^2]}
 \frac{e^{-y^2/(4Bv)}}{\sqrt{4\pi Bv}} .
 \label{eq:positive}
\end{equation}
For every $v>0$ the integrand is positive and decreases
with $|x|$. Thus at fixed $y$ the leading contribution to
$G(x,y)-n_0$ on the infinite plane decreases with $|x|$, as
used in Sec.~\ref{sec:profiles}.

\subsection{Bound on the transverse amplitude}
\label{app:bound}

The bound on the amplitude $b$ of the $1/|y|$ correction
[Sec.~\ref{sec:amplitude}, Fig.~\ref{fig:response}(a)] follows
from a bound on the occupation at small momenta along $x$. In the
phase theory, $n_0/A$ sets both $b$ and the coefficient of the
$1/|q|$ divergence.

At fixed $\bq\ne0$ let $\mathcal N(\bq)=\lim_{V\to\infty}VP(\bq)$.
Write $b_j=X_j+iY_j$ with Hermitian components. Removing the
ordering field after the thermodynamic limit selects a state
with $\langle X_j\rangle=\sqrt{n_0}$. With $V^{-1/2}$ Fourier
normalization, $|\langle[n_{-\bq},Y_{\bq}]\rangle|^2=n_0$.
For $f(\bq)=\langle[n_{-\bq},[H,n_{\bq}]]\rangle$, the
Bogoliubov inequality \cite{Hohenberg1967} gives
\begin{equation}
 \mathcal N(\bq)\ge
 \tfrac12\langle\{Y_{\bq},Y_{-\bq}\}\rangle
 \ge \frac{T n_0}{f(\bq)} .
\end{equation}
Inversion symmetry and half filling cancel the mixed terms.
The longitudinal contribution to $\mathcal N$ from
$X_j-\sqrt{n_0}$ is nonnegative. For momentum along $x$,
\begin{equation}
 f(q,0)=4\tx\sum_{r\ge1}\frac{1-\cos(qr)}{r^2}\,G(r,0).
\end{equation}
The limit $G(r,0)\to n_0$ fixes
$f(q,0)=2\pi\tx n_0|q|+o(|q|)$. Any finite set of bonds
contributes $O(q^2)$. At large separations where
$|G(r,0)-n_0|<\epsilon$, replacing $G(r,0)$ by $n_0$ costs at most
$2\tx\epsilon D_x(q)$. Thus order implies
$\liminf_{q\to0}|q|\mathcal N(q,0)\ge T/(2\pi\tx)$.
Equation~(\ref{eq:bmin}) further uses the phase theory limit
$|q|\mathcal N(q,0)\to n_0T/A$ and Eq.~(\ref{eq:axes}).

\section{One-body correlations at finite separations}
\label{app:profiles}

We use the fit in Fig.~\ref{fig:profiles}(a),(b) to predict
$G(x,y)$ along the paths $(x,y)=(4n^2,cn)$ in
Fig.~\ref{fig:cuts}(a). Each path keeps $u=\lambda c/2$ fixed
for $n>0$, so Eq.~(\ref{eq:shape}) predicts that the leading
term in $G(x,y)-n_0$ decays as $1/n$ on the infinite plane.
Figure~\ref{fig:cuts}(b) compares QMC with the corresponding
prediction for the periodic lattice [Eq.~(\ref{eq:periodic})].

Figure~\ref{fig:cuts}(c),(d) extends the predictions of
Fig.~\ref{fig:msaxes} to $G(0,y)$ on the transverse axis.
We use the same reference values $G(L_x/2,0)$ in
Eq.~(\ref{eq:reference}) without further fitting.
The absolute rms deviation from QMC over $4\le y\le L_y/2$
is $1.83\times10^{-4}$, counting each lattice once.

\bibliographystyle{apsrev4-2}
\bibliography{references}

@article{Hohenberg1967,
  author = {Hohenberg, P. C.},
  title = {Existence of Long-Range Order in One and Two Dimensions},
  journal = {Phys. Rev.},
  volume = {158},
  pages = {383--386},
  year = {1967},
  doi = {10.1103/PhysRev.158.383}
}

@article{MerminWagner1966,
  author = {Mermin, N. D. and Wagner, H.},
  title = {Absence of Ferromagnetism or Antiferromagnetism in One- or Two-Dimensional Isotropic Heisenberg Models},
  journal = {Phys. Rev. Lett.},
  volume = {17},
  pages = {1133--1136},
  year = {1966},
  doi = {10.1103/PhysRevLett.17.1133}
}

@article{Berezinskii1971,
  author = {Berezinskii, V. L.},
  title = {Destruction of long-range order in one-dimensional and two-dimensional systems having a continuous symmetry group {I}. Classical systems},
  journal = {Sov. Phys. JETP},
  volume = {32},
  pages = {493--500},
  year = {1971}
}

@article{KosterlitzThouless1973,
  author = {Kosterlitz, J. M. and Thouless, D. J.},
  title = {Ordering, metastability and phase transitions in two-dimensional systems},
  journal = {J. Phys. C},
  volume = {6},
  pages = {1181--1203},
  year = {1973},
  doi = {10.1088/0022-3719/6/7/010}
}

@article{Peter2012,
  author = {Peter, Daniel and M\"uller, Steffen and Wessel, Stefan and B\"uchler, Hans Peter},
  title = {Anomalous Behavior of Spin Systems with Dipolar Interactions},
  journal = {Phys. Rev. Lett.},
  volume = {109},
  pages = {025303},
  year = {2012},
  doi = {10.1103/PhysRevLett.109.025303}
}

@article{Defenu2023,
  author = {Defenu, Nicol\`o and Donner, Tobias and Macr\`i, Tommaso and Pagano, Guido and Ruffo, Stefano and Trombettoni, Andrea},
  title = {Long-range interacting quantum systems},
  journal = {Rev. Mod. Phys.},
  volume = {95},
  pages = {035002},
  year = {2023},
  doi = {10.1103/RevModPhys.95.035002}
}

@article{Diessel2023,
  author = {Diessel, Oriana K. and Diehl, Sebastian and Defenu, Nicol\`o and Rosch, Achim and Chiocchetta, Alessio},
  title = {Generalized Higgs mechanism in long-range-interacting quantum systems},
  journal = {Phys. Rev. Res.},
  volume = {5},
  pages = {033038},
  year = {2023},
  doi = {10.1103/PhysRevResearch.5.033038}
}

@article{Defenu2016Axes,
  author = {Nicol{\`o} Defenu and Andrea Trombettoni and Stefano Ruffo},
  title = {Anisotropic long-range spin systems},
  journal = {Phys. Rev. B},
  volume = {94},
  pages = {224411},
  year = {2016},
  doi = {10.1103/PhysRevB.94.224411}
}

@article{Caracciolo2003,
  author = {Sergio Caracciolo and Andrea Gambassi and Massimiliano Gubinelli and Andrea Pelissetto},
  title = {Shape dependence of the finite-size scaling limit in a strongly anisotropic {$O(\infty)$} model},
  journal = {Eur. Phys. J. B},
  volume = {34},
  pages = {205--217},
  year = {2003},
  doi = {10.1140/epjb/e2003-00213-5}
}

@article{Yasuda2013,
  author = {Shinya Yasuda and Synge Todo},
  title = {Monte Carlo simulation with aspect ratio optimization: Anomalous anisotropic scaling in dimerized antiferromagnet},
  journal = {Phys. Rev. E},
  volume = {88},
  pages = {061301(R)},
  year = {2013},
  doi = {10.1103/PhysRevE.88.061301}
}

@article{Hucht2002,
  author = {Alfred Hucht},
  title = {On the symmetry of universal finite-size scaling functions in anisotropic systems},
  journal = {J. Phys. A},
  volume = {35},
  pages = {L481--L487},
  year = {2002},
  doi = {10.1088/0305-4470/35/31/103}
}

@article{Ribeiro2024Dissipation,
  author = {Ribeiro, Afonso L. S. and McClarty, Paul and Ribeiro, Pedro and Weber, Manuel},
  title = {Dissipation-induced long-range order in the one-dimensional {Bose-Hubbard} model},
  journal = {Phys. Rev. B},
  volume = {110},
  pages = {115145},
  year = {2024},
  doi = {10.1103/PhysRevB.110.115145},
  eprint = {2311.07683},
  archivePrefix = {arXiv}
}

@article{Sbierski2024Dipolar,
  author = {Sbierski, Bj{\"o}rn and Bintz, Marcus and Chatterjee, Shubhayu and Schuler, Michael and Yao, Norman Y. and Pollet, Lode},
  title = {Magnetism in the two-dimensional dipolar {XY} model},
  journal = {Phys. Rev. B},
  volume = {109},
  pages = {144411},
  year = {2024},
  doi = {10.1103/PhysRevB.109.144411},
  eprint = {2305.03673},
  archivePrefix = {arXiv}
}

@article{KuklovCorrelations,
 author={Anatoly Kuklov and Lode Pollet and Nikolay Prokof'ev and Leo Radzihovsky and Boris Svistunov},
 title={Universal correlations as fingerprints of transverse quantum fluids},
 journal={Phys. Rev. A}, volume={109}, pages={L011302}, year={2024},
 doi={10.1103/PhysRevA.109.L011302}
}

@article{Evertz,
 author={Hans Gerd Evertz},title={The loop algorithm},journal={Adv. Phys.},
 volume={52},pages={1--66},year={2003}
}

@article{Bruno2001,
  author={Bruno, Patrick},
  title={Absence of Spontaneous Magnetic Order at Nonzero Temperature in One- and Two-Dimensional {Heisenberg} and {XY} Systems with Long-Range Interactions},
  journal={Phys. Rev. Lett.}, volume={87}, pages={137203}, year={2001},
  doi={10.1103/PhysRevLett.87.137203}
}

@article{Yao2025LongXY,
  author={Yao, Dingyun and Xiao, Tianning and Zhang, Chao and Deng, Youjin and Fan, Zhijie},
  title={Nonclassical regime of the two-dimensional long-range {XY} model: A comprehensive {Monte Carlo} study},
  journal={Phys. Rev. B}, volume={112}, pages={144429}, year={2025},
  doi={10.1103/yghs-p5mg}
}

@article{Hu2026Quasi,
  author={Hu, Minghui and Zhang, Chao and Zhang, Dajun and Sun, Yanan and Deng, Youjin and Lv, Jian-Ping},
  title={Long-Range Order in a Strictly Short-Range Quasi-{2D} {XY} Model: When Critical Fluctuations Matter},
  journal={Phys. Rev. Lett.}, volume={136}, pages={237101}, year={2026},
  doi={10.1103/1jkm-kybr}
}

@article{Soyler2009Superclimb,
  author={S{\"o}yler, S. G. and Kuklov, A. B. and Pollet, L. and Prokof'ev, N. V. and Svistunov, B. V.},
  title={Underlying Mechanism for the Giant Isochoric Compressibility of Solid {$^{4}$He}: Superclimb of Dislocations},
  journal={Phys. Rev. Lett.}, volume={103}, pages={175301}, year={2009},
  doi={10.1103/PhysRevLett.103.175301}
}

@article{Kuklov2022Supertransport,
  author={Kuklov, Anatoly B. and Pollet, Lode and Prokof'ev, Nikolay V. and Svistunov, Boris V.},
  title={Supertransport by Superclimbing Dislocations in {$^{4}$He}: When All Dimensions Matter},
  journal={Phys. Rev. Lett.}, volume={128}, pages={255301}, year={2022},
  doi={10.1103/PhysRevLett.128.255301}
}

@article{Radzihovsky2023Edge,
  author={Radzihovsky, Leo and Kuklov, Anatoly and Prokof'ev, Nikolay and Svistunov, Boris},
  title={Superfluid Edge Dislocation: Transverse Quantum Fluid},
  journal={Phys. Rev. Lett.}, volume={131}, pages={196001}, year={2023},
  doi={10.1103/PhysRevLett.131.196001}
}

@article{Kuklov2024Fluids,
  author={Kuklov, Anatoly and Prokof'ev, Nikolay and Radzihovsky, Leo and Svistunov, Boris},
  title={Transverse quantum fluids},
  journal={Phys. Rev. B}, volume={109}, pages={L100502}, year={2024},
  doi={10.1103/PhysRevB.109.L100502}
}

@article{Zhang2024Superclimb,
  author={Zhang, Chao and Boninsegni, Massimo and Kuklov, Anatoly and Prokof'ev, Nikolay and Svistunov, Boris},
  title={Superclimbing modes in transverse quantum fluids: Signature statistical and dynamical features},
  journal={Phys. Rev. B}, volume={109}, pages={214519}, year={2024},
  doi={10.1103/PhysRevB.109.214519}
}

@article{Kuklov2025Review,
  author={Kuklov, Anatoly and Pollet, Lode and Prokof'ev, Nikolay and Svistunov, Boris},
  title={Transverse Quantum Superfluids},
  journal={Annu. Rev. Condens. Matter Phys.}, volume={16}, pages={209--228}, year={2025},
  doi={10.1146/annurev-conmatphys-042924-103908}
}

@article{Yan2018Baths,
  author={Yan, Zheng and Pollet, Lode and Lou, Jie and Wang, Xiaoqun and Chen, Yan and Cai, Zi},
  title={Interacting lattice systems with quantum dissipation: A quantum {Monte Carlo} study},
  journal={Phys. Rev. B}, volume={97}, pages={035148}, year={2018},
  doi={10.1103/PhysRevB.97.035148}
}

@article{Yan2023Erratum,
  author={Yan, Zheng and Pollet, Lode and Lou, Jie and Wang, Xiaoqun and Chen, Yan and Cai, Zi},
  title={Erratum: Interacting lattice systems with quantum dissipation: A quantum {Monte Carlo} study [{Phys. Rev. B} \textbf{97}, 035148 (2018)]},
  journal={Phys. Rev. B}, volume={108}, pages={199905}, year={2023},
  doi={10.1103/PhysRevB.108.199905}
}

@article{RP2025,
  author={Radzihovsky, Leo and Pellett, Emil},
  title={Quantum Phases and Transitions of Bosons on a Comb Lattice},
  journal={Phys. Rev. Lett.}, volume={135}, pages={016001}, year={2025},
  doi={10.1103/dljc-j3z7}
}

@article{KuklovDomain2024,
  author={Kuklov, Anatoly and Prokof'ev, Nikolay and Svistunov, Boris},
  title={Autonomous dynamics of two-dimensional insulating domain with superclimbing edges},
  journal={Phys. Rev. Res.}, volume={6}, pages={033008}, year={2024},
  doi={10.1103/PhysRevResearch.6.033008}
}

@article{Lobos2009Wire,
  author={Lobos, Alejandro M. and Iucci, An{\'i}bal and M{\"u}ller, Markus and Giamarchi, Thierry},
  title={Dissipation-driven phase transitions in superconducting wires},
  journal={Phys. Rev. B}, volume={80}, pages={214515}, year={2009},
  doi={10.1103/PhysRevB.80.214515}
}

@misc{Cazalilla2026Ohmic,
  author={Cazalilla, Miguel A.},
  title={Superconductor-``{Metal}'' Transition of One-dimensional Interacting Bosons with {Ohmic} Quantum Dissipation},
  eprint={2605.30746}, archivePrefix={arXiv}, year={2026}
}

@misc{ZhangClassical,
  author={Zhang, Chao and Hu, Minghui and Zhang, Dajun and Sun, Yanan and Deng, Youjin and Lv, Jian-Ping},
  title={Classical counterpart of an incoherent transverse quantum fluid},
  year={2026}, note={unpublished}
}

@article{Orignac2025LRH,
  author={Orignac, Edmond},
  title={One-dimensional {Bose-Hubbard} model with long-range hopping},
  journal={Phys. Rev. B}, volume={112}, pages={045424}, year={2025},
  doi={10.1103/sn2d-l7xr}
}
\end{document}